\documentclass[runningheads]{llncs}

\usepackage[T1]{fontenc}
\usepackage{amsmath,amssymb}
\usepackage{newtxtext}
\usepackage[varvw]{newtxmath}
\usepackage{bm}
\usepackage{graphicx}
\usepackage{booktabs}
\usepackage{adjustbox}

\begin{document}

\title{Corporate Bond Valuation with Machine Learning: Model Choice and Investment Performance}
\titlerunning{Corporate Bond Valuation with Machine Learning}




\author{
    Kaname Imagawa\inst{1,2}
    \thanks{The views and opinions expressed in this paper are those of
    the author and do not represent the official views of the
    affiliated institutions. All remaining errors are the author's own.}
}

\authorrunning{K. Imagawa}

\institute{
    Innovation Lab, Nomura Asset Management, Tokyo, Japan
    \and
    Graduate School of Business Administration,
    Hitotsubashi University, Tokyo, Japan\\
    \email{jtvjeap@gmail.com}
}

\maketitle

\begin{abstract}
This study examines how corporate bond valuation model choice
affects spread explanatory power, relative valuation,
and investment performance.
Using USD-denominated investment-grade corporate bonds,
we compare a linear regression model and four tree-based models.
Boosting-based models achieve superior estimation performance,
but estimation performance is not clearly associated with
investment performance.
Investment strategies based on similar bonds identified by
trained models tend to outperform those based on model-estimated
values, particularly from 2010 onward.
Portfolio turnover decreases monotonically with the number of similar bonds.
These findings highlight the importance of both model selection
and how information from trained models is utilized.

\end{abstract}


\section{Introduction}
\label{sec:introduction}

Corporate bond spreads vary with issuer creditworthiness, industry,
and maturity. Identifying relatively cheap bonds requires
accounting for these characteristics.
Alongside linear regression, machine learning models have been
employed to capture nonlinear relationships and interactions
among explanatory variables.

However, superior estimation performance does not necessarily
imply better investment performance.
This study examines how model choice and the use of information
from trained models affect spread explanatory power
and investment performance.

\subsection{Related Work}

Several studies have investigated credit spread estimation using
machine learning.
Hu et al.~\cite{Hu_et_al:2019} compare linear regression and
machine learning models for credit default swap (CDS) spread estimation,
while Mercadier and Lardy~\cite{Mercadier_and_Lardy:2019}
employ random forests.
Machine learning has also been applied to corporate bond return
prediction~\cite{Bell_et_al:2026,Fang_et_al:2026,Li_et_al:2026}.

In corporate bond value investing,
Houweling and van Zundert~\cite{Houweling_and_van_Zundert:2017}
and 't Hoen et al.~\cite{tHoen_et_al:2025}
construct value measures using linear regression and machine learning,
respectively.
Imagawa~\cite{Imagawa:2026} examines the relationship between
unexplained cross-sectional spread variance and value strategy performance.

Machine learning has also been used to identify comparable assets.
Jeyapaulraj et al.~\cite{Jeyapaulraj_et_al:2022}
define corporate bond similarity using random forests,
while Geertsema and Lu~\cite{Geertsema_and_Lu:2023}
identify comparable firms using gradient boosting.
Saha et al.~\cite{Saha_et_al:2024}
employ CatBoost to investigate similarity-based valuation
and investment strategies in the US municipal bond market.

Building on these studies, we examine how valuation model choice
affects spread explanatory power and relative valuation.
Applying the methodology of Saha et al.~\cite{Saha_et_al:2024}
to corporate bonds, we compare investment strategies based on
model-estimated values and similar bonds.
We also examine how model choice, tree weighting schemes,
and the number of similar bonds affect investment performance
and portfolio turnover.

\subsection{Research Framework and Main Findings}

This study examines USD-denominated investment-grade corporate bonds issued by North American issuers over the sample period from February 2006 to November 2026.

Five valuation models, weighted least squares (WLS), decision tree (DT), random forest (RF), LightGBM (LGBM), and CatBoost (CatB), are estimated using month-end cross-sectional data.
Out-of-sample (OOS) predictions are obtained through issuer-level data partitioning.

We construct two relative value measures:
RVD, the difference between observed and model-estimated log spreads, and RVM, the difference between the observed log spread and the median log spread of similar bonds.
For RVM, we consider alternative tree weighting schemes
and numbers of similar bonds.
Quintile portfolios are constructed while controlling for
industry, credit rating, and maturity.

In the OOS evaluation, DT and RF exhibit lower coefficients of determination ($R^2$) than WLS, whereas LGBM and CatB exhibit higher $R^2$.
Relative valuations are similar within the DT--RF
and LGBM--CatB pairs, suggesting that learning approaches
may matter more than individual algorithms.
The time-series dynamics of spread explanatory power
are also similar across models.

RVD-based strategies perform well across all models,
with annualized return differences between the cheapest
and richest quintiles ranging from $3.77\%$ to $4.21\%$.
However, estimation performance is not clearly associated
with investment performance.

From 2010 onward, RVM improves the information ratio (IR)
relative to RVD in 19 of 20 specifications.
The average IR improvement is highest with 50 similar bonds,
while portfolio turnover decreases monotonically
with the number of similar bonds.
These findings suggest that not only model choice
but also how information from trained models is utilized
matters for investment performance.

The remainder of this paper is organized as follows.
Section~\ref{sec:valuation_models} describes the valuation models
and relative value measures,
Section~\ref{sec:investment_strategy} the investment strategies
and performance evaluation,
Section~\ref{sec:data_and_training} the data and training methodology,
and Section~\ref{sec:results} the empirical results.
Section~\ref{sec:conclusion} concludes.

\section{Corporate Bond Valuation Models}
\label{sec:valuation_models}

This section introduces corporate bond valuation models
and their estimation performance metrics
(Section~\ref{subsec:valuation_models_performance}),
followed by bond similarity and relative value measures
(Section~\ref{subsec:similarity_relative_value}).

\subsection{Valuation Models and Estimation Performance}
\label{subsec:valuation_models_performance}

This subsection describes the corporate bond valuation models
and the measures used to evaluate their estimation performance.

Corporate bond valuation models are estimated using cross-sectional
data at each time $t$:
\begin{align*}
  y_{i,t}
  =
  F_t^{(m)}(\bm{x}_{i,t})
  +
  \varepsilon_{i,t}^{(m)}.
\end{align*}
Here, $y_{i,t}$ is the natural logarithm of the option-adjusted spread
(OAS) of bond $i$, $\bm{x}_{i,t}$ is the vector of explanatory variables,
$F_t^{(m)}$ is the valuation function of model $m$,
and $\varepsilon_{i,t}^{(m)}$ is the error term.

We employ five models:
Weighted Least Squares (WLS), Decision Tree (DT),
Random Forest (RF; \cite{Breiman:2001}),
LightGBM (LGBM; \cite{Ke_et_al:2017}), and
CatBoost (CatB; \cite{Prokhorenkova_et_al:2018}).
The model set is denoted by
$\mathcal{M}:=\{\mathrm{WLS}, \mathrm{DT}, \mathrm{RF},
\mathrm{LGBM}, \mathrm{CatB}\}$,
and its tree-based subset by
$\mathcal{M}_{\mathrm{tree}}:=\{\mathrm{DT}, \mathrm{RF},
\mathrm{LGBM}, \mathrm{CatB}\}$.
DT employs a single decision tree, while RF, LGBM, and CatB
are ensemble models.
RF employs bagging, averaging predictions from trees independently
trained on bootstrap samples.
LGBM and CatB employ boosting, sequentially adding trees
to reduce prediction errors.
For $m \in \mathcal{M}$, the predicted value is given by
$\widehat{y}_{i,t}^{(m)}=\widehat{F}_t^{(m)}(\bm{x}_{i,t})$,
where $\widehat{F}_t^{(m)}$ is the trained prediction function.

Following previous studies
\cite{Hu_et_al:2019,Mercadier_and_Lardy:2019,Saha_et_al:2024},
we evaluate estimation performance using the root mean squared
error (RMSE), mean absolute error (MAE), and coefficient of
determination ($R^2$).
These metrics are computed at each time using market value weights and compared based on their arithmetic means over time. In addition to OOS evaluation, we conduct in-sample (IS) evaluation for WLS.

\subsection{Similarity and Relative Value Measures}
\label{subsec:similarity_relative_value}

This subsection defines bond similarity based on trained decision trees
and introduces two relative value measures, RVD and RVM.

For $m \in \mathcal{M}$, we define RVD as the valuation residual:
\begin{align*}
  \mathrm{RVD}_{i,t}^{(m)}
  :=
  y_{i,t}
  -
  \widehat{F}_t^{(m)}(\bm{x}_{i,t}).
\end{align*}
For $m \in \mathcal{M}_{\mathrm{tree}}$,
following Saha et al.~\cite{Saha_et_al:2024},
we define bond similarity using trained decision trees.
Let $N_t^{(m)}$ denote the number of trees and
$v_{\ell,t}^{(m)}(i)$ the leaf index of bond $i$ in tree $\ell$.
The similarity between bonds $i$ and $j$ is defined as
\begin{align*}
  P_t^{(m)}(i,j)
  :=
  \sum_{\ell=1}^{N_t^{(m)}}
  \Delta_{\ell,t}^{(m)}
  I\left(
    v_{\ell,t}^{(m)}(i)
    =
    v_{\ell,t}^{(m)}(j)
  \right).
\end{align*}
Here, $I(\cdot)$ is the indicator function and
$\Delta_{\ell,t}^{(m)}$ is the tree weight, satisfying
$\sum_{\ell=1}^{N_t^{(m)}}\Delta_{\ell,t}^{(m)}=1$.
With nonnegative weights, similarity ranges from $0$ to $1$.

For DT, we set $\Delta_{1,t}^{(\mathrm{DT})}=1$,
while RF assigns equal weights
$\Delta_{\ell,t}^{(\mathrm{RF})}=1/N_t^{(\mathrm{RF})}$.
For $m \in \{\mathrm{LGBM}, \mathrm{CatB}\}$,
we consider both equal weighting (EW) and error-reduction weighting (RW), with the latter defined as
\begin{align*}
  \Delta_{\ell,t}^{(m)}
  :=
  \frac{
    \max\left\{
      E_t^{(m)}(\ell-1)-E_t^{(m)}(\ell),0
    \right\}
  }{
    \displaystyle
    \sum_{r=1}^{N_t^{(m)}}
    \max\left\{
      E_t^{(m)}(r-1)-E_t^{(m)}(r),0
    \right\}
  }.
\end{align*}
Here, $E_t^{(m)}(\ell)$ denotes the market-value-weighted RMSE
on the training set using the first $\ell$ trees,
with $E_t^{(m)}(0)$ computed using the market-value-weighted mean
of the dependent variable on the training set as the initial prediction.

Let $\mathcal{N}_{i,t}^{(m)}(k)$ denote the set of the $k$ most
similar bonds to bond $i$, excluding bond $i$ itself.
Following Saha et al.~\cite{Saha_et_al:2024},
we consider $k \in \{5,10,50,100\}$.
RVM is defined as
\begin{align*}
  \mathrm{RVM}_{i,t}^{(m)}(k)
  :=
  y_{i,t}
  -
  \underset{j \in \mathcal{N}_{i,t}^{(m)}(k)}
  {\operatorname{median}}
  y_{j,t}.
\end{align*}
While RVD uses model predictions as valuation benchmarks,
RVM uses the median of the observed values of similar bonds.
For both measures, positive (negative) values indicate
potentially cheap (rich) bonds.

\section{Investment Strategies}
\label{sec:investment_strategy}

This section describes portfolio construction
(Section~\ref{subsec:portfolio_construction})
and performance metrics
(Section~\ref{subsec:performance_metrics}).

\subsection{Portfolio Construction}
\label{subsec:portfolio_construction}

This subsection describes the construction of quintile portfolios
based on RVD and RVM.

To control for differences in bond characteristics,
we classify eligible bonds into a maximum of 220 cells based on
industry (11 categories), credit rating (AAA, AA, A, and BBB),
and average life (1--3, 3--5, 5--7, 7--10, and 10--20 years).

Within each cell, bonds are sorted into quintiles by RVD or RVM.
Bonds in the same quintile across cells are pooled into
market-value-weighted portfolios.
Q1 and Q5 denote the cheapest and richest quintiles,
respectively.
We evaluate the investment performance of Q1--Q5
and the portfolio turnover of Q1.

Cells containing fewer than five bonds are excluded.
The benchmark is the market-value-weighted portfolio of all
eligible bonds. All portfolios are rebalanced monthly.

\subsection{Performance Evaluation}
\label{subsec:performance_metrics}

This subsection defines credit returns and the measures
used to evaluate investment performance and portfolio turnover.

The credit return of bond $i$ from time $t$ to $t+1$ is defined as
\begin{align*}
  r_{i,t+1}
  :=
  \mathrm{OAS}_{i,t}\Delta t
  -
  D_{i,t}\Delta\mathrm{OAS}_{i,t+1},
\end{align*}
where $D_{i,t}$ is the spread duration,
$\Delta t$ is the holding period,
and $\Delta\mathrm{OAS}_{i,t+1}$ is the difference in OAS
between time $t+1$ and time $t$.
This approximates the total return excluding interest rate carry
and price changes attributable to interest rate movements.

Following 't Hoen et al.~\cite{tHoen_et_al:2025},
we evaluate annualized excess return (AR),
annualized tracking error (TE), information ratio (IR),
maximum drawdown (MDD), and annualized turnover (TO).
AR and TE annualize the arithmetic mean and standard deviation
of monthly excess returns, respectively, and IR is defined as AR/TE.
MDD is defined as the maximum peak-to-trough decline
in cumulative excess returns, computed as the sum of monthly
excess returns.
TO annualizes the sum of absolute changes in bond weights
upon rebalancing.

\section{Data and Training Methodology}
\label{sec:data_and_training}

This section describes the data (Section~\ref{subsec:data})
and training methodology (Section~\ref{subsec:training}).

\subsection{Data}
\label{subsec:data}

This subsection describes the bond universe, sample period,
and explanatory variables used in the valuation models.

The bond universe is drawn from the ICE BofA Global Corporate
\& High Yield Index using the screening criteria in
Table~\ref{tab:universe}.
The sample consists of month-end cross-sectional data
from February 2006 to November 2026.
\begin{table}[t]
  \centering
  \caption{Screening criteria for the bond universe.}
  \label{tab:universe}
  \small
  \begin{tabular}{p{2.0cm}p{9.0cm}}
    \toprule
    Item & Criterion \\
    \midrule
    Index & ICE BofA Global Corporate \& High Yield \\
    Currency & USD \\
    Credit rating & BBB$-$ or above \\
    Maturity & Average life $\leq 20$ years \\
    Seniority & Senior, Secured, Senior Non-Preferred \\
    Call type & Non-call, Make-whole, Make-whole-call \\
    Region & United States and Canada \\
    \bottomrule
  \end{tabular}
\end{table}

Table~\ref{tab:features} summarizes the explanatory variables
used in the valuation models.
\begin{table}[t]
  \centering
  \caption{Explanatory variables used in the valuation models.}
  \label{tab:features}
  \small
  \begin{tabular}{p{2.8cm}p{2.0cm}p{6.2cm}}
    \toprule
    Variable & Type & Description \\
    \midrule
    Industry
      & Categorical
      & 11 industry categories \\
    Credit rating
      & Categorical
      & ICE BofA composite rating (10 categories) \\
    Maturity
      & Continuous Categorical
      & Average life (categorical for WLS only) \\
    Amount outstanding
      & Continuous
      & Outstanding principal amount \\
    Bond age
      & Continuous
      & Number of years since issuance \\
    \bottomrule
  \end{tabular}
\end{table}
The 11 industry categories comprise basic materials, capital goods,
consumer discretionary, consumer staples, energy,
telecommunications/media/IT, banking, insurance,
financial services, utilities, and real estate.
For WLS, average life is categorized into five groups
(1--3, 3--5, 5--7, 7--10, and 10--20 years)
to capture nonlinear maturity effects.

To ensure broad coverage of the USD investment-grade corporate
bond market, we restrict the explanatory variables to basic bond
characteristics, excluding issuer-level financial and equity market
information due to their limited availability.

\subsection{Training Methodology}
\label{subsec:training}

This subsection describes the data partitioning procedure,
model training, and hyperparameter selection.

Following Hu et al.~\cite{Hu_et_al:2019} and
Saha et al.~\cite{Saha_et_al:2024},
we randomly partition all issuers observed during the sample period
into five subsets, $\mathcal{I}_1,\ldots,\mathcal{I}_5$.
At each time, three subsets are used for training,
one for hyperparameter selection (validation),
and one for calculating OOS relative value measures (test).
By rotating the test set, we obtain OOS measures for all bonds.
The random partitioning is repeated ten times,
and the resulting relative value measures are averaged
for each bond at each time.
Table~\ref{tab:hyperparameters} presents the hyperparameter settings.
\begin{table}[t]
  \centering
  \caption{Hyperparameter search ranges and fixed values.
    WLS has no hyperparameters to optimize.
    Dashes indicate non-applicable parameters.
    Random seeds are fixed.}
  \label{tab:hyperparameters}
  \small
  \setlength{\tabcolsep}{3pt}
  \renewcommand{\arraystretch}{1.2}
  \begin{adjustbox}{max width=\linewidth}
    \begin{tabular}{lcccc}
      \toprule
      Hyperparameter
        & DT & RF & LGBM & CatB \\
      \midrule
      Number of trees
        & -- & 50 & 50 & 500 \\
      Maximum depth
        & 3--15 & 3--9 & 3--9 & 4--8 \\
      Maximum leaves
        & 8--128 & 8--128 & 15--63 & -- \\
      Minimum samples per leaf
        & 1--20 & 1--20 & 5--40 & -- \\
      Feature sampling fraction
        & 0.5--1.0 & 1.0 & 1.0 & 1.0 \\
      Learning rate
        & -- & -- & 0.03--0.2 & 0.01--0.2 \\
      \bottomrule
    \end{tabular}
  \end{adjustbox}
\end{table}

\section{Empirical Results}
\label{sec:results}

This section compares estimation performance
(Section~\ref{subsec:model_performance}),
relative valuation (Section~\ref{subsec:relative_value_comparison}),
and investment performance (Section~\ref{subsec:investment_performance})
across valuation models.

\subsection{Estimation Performance of Valuation Models}
\label{subsec:model_performance}

This subsection compares estimation performance across valuation models
and examines the time-series dynamics of their explanatory power.

Table~\ref{tab:model_performance} compares estimation performance
across valuation models.
\begin{table}[t]
  \centering
  \caption{Estimation performance of corporate bond valuation models.
    Each metric is computed at each time using market value weights
    and averaged arithmetically over time.
    WLS (IS) is evaluated using in-sample predictions,
    while all other specifications are evaluated using OOS predictions.
    The evaluation samples and market value weights
    are identical across all specifications.}
  \label{tab:model_performance}
  \small
  \setlength{\tabcolsep}{8pt}
  \renewcommand{\arraystretch}{1.2}
  \begin{tabular}{lrrr}
    \toprule
    Model & RMSE & MAE & $R^2$ \\
    \midrule
    WLS (IS)  & 0.2693 & 0.1986 & 0.7670 \\
    WLS (OOS) & 0.2856 & 0.2121 & 0.7360 \\
    DT        & 0.2970 & 0.2156 & 0.7066 \\
    RF        & 0.2951 & 0.2138 & 0.7109 \\
    LGBM      & 0.2695 & 0.1935 & 0.7582 \\
    CatB      & 0.2676 & 0.1918 & 0.7624 \\
    \bottomrule
  \end{tabular}
\end{table}
DT and RF exhibit lower $R^2$ than WLS (OOS), indicating that
greater model flexibility does not necessarily improve estimation
performance. RF marginally outperforms DT across all metrics.

In the OOS evaluation, LGBM and CatB outperform all other models
across all metrics.
The difference in $R^2$ between LGBM and CatB is approximately
0.4 percentage points, compared with 4.7--5.2 percentage points
between RF and the boosting models.
These results suggest that the choice between bagging and boosting
may matter more than the choice of a specific boosting algorithm.

The $R^2$ of WLS (IS) exceeds that of WLS (OOS) by approximately
3.1 percentage points and is higher than those of LGBM and CatB.
Thus, differences in evaluation methods should be considered
when comparing estimation performance across models.

\begin{figure}[t]
  \centering
  \includegraphics[width=0.8\linewidth]{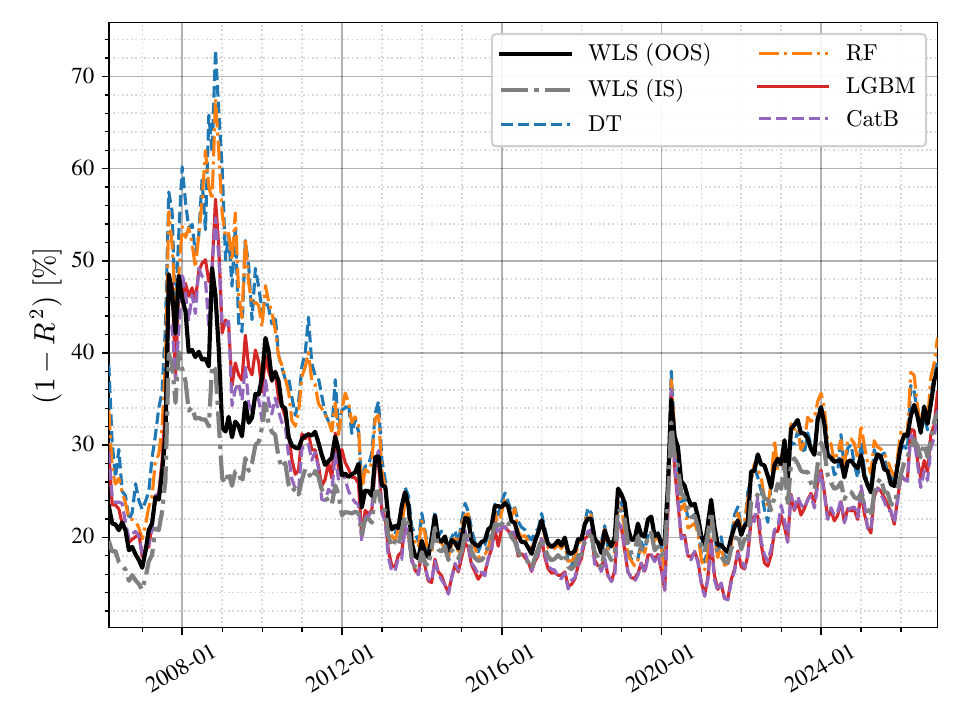}
  \caption{Time-series dynamics of $1-R^2$ across valuation models.
    $R^2$ is computed at each time using market value weights.
    WLS (IS) is evaluated using in-sample predictions,
    while all other models are evaluated using out-of-sample predictions.
    The evaluation samples and market value weights
    are identical across all models.}
  \label{fig:model_performance_timeseries}
\end{figure}

Figure~\ref{fig:model_performance_timeseries} presents
the time-series dynamics of $1-R^2$.
Despite differences in explanatory power across models,
their time-series dynamics are similar.
All models exhibit declining explanatory power during
the 2008 financial crisis and the COVID-19 shock in 2020.
WLS (IS) and WLS (OOS) also exhibit similar dynamics.
These results suggest that the time-series dynamics of
spread explanatory power may be robust to both model choice
and evaluation methods.

Imagawa~\cite{Imagawa:2026} examines the relationship between
the proportion of unexplained cross-sectional spread variance
and financial market uncertainty.
Changes in market conditions may increase the relative importance
of omitted factors in explaining credit spreads.
Thus, changes in market conditions, as well as model choice
and training methodology, should be considered when interpreting
the time-series dynamics of explanatory power.

In the OOS evaluation, LGBM and CatB exhibit similar dynamics
and outperform RF during most of the sample period,
consistent with Table~\ref{tab:model_performance}.
Around the financial crisis, however, WLS (OOS) frequently
outperforms DT and RF.
One possible explanation is that the smaller numbers of bonds
and issuers in the early sample period limit the ability of
tree-based models to learn nonlinear relationships and interactions.

\subsection{Comparison of Relative Value Measures Across Models}
\label{subsec:relative_value_comparison}

This subsection examines how model choice affects
individual bond valuations.

Since quintile portfolios depend on relative value rankings,
we use rank correlations to examine similarities in individual
bond valuations across models.

Table~\ref{tab:rvd_rank_correlation} reports pairwise rank correlations of RVD.
\begin{table}[t]
  \centering
  \caption{Pairwise RVD rank correlations across models.
    Cross-sectional Spearman rank correlations are computed
    at each time and averaged arithmetically over time.
    WLS (IS) uses RVD based on in-sample predictions,
    while all other models use RVD based on out-of-sample predictions.}
  \label{tab:rvd_rank_correlation}
  \small
  \setlength{\tabcolsep}{6pt}
  \renewcommand{\arraystretch}{1.2}
  \begin{tabular}{lcccccc}
    \toprule
    & WLS (IS) & WLS (OOS) & DT & RF & LGBM & CatB \\
    \midrule
    WLS (IS)  & 1.000 &       &       &       &       &       \\
    WLS (OOS) & 0.993 & 1.000 &       &       &       &       \\
    DT        & 0.746 & 0.758 & 1.000 &       &       &       \\
    RF        & 0.760 & 0.773 & 0.962 & 1.000 &       &       \\
    LGBM      & 0.808 & 0.821 & 0.901 & 0.919 & 1.000 &       \\
    CatB      & 0.809 & 0.822 & 0.875 & 0.895 & 0.969 & 1.000 \\
    \bottomrule
  \end{tabular}
\end{table}
Correlations between WLS (OOS) and tree-based models range from
0.758 to 0.822, below those among tree-based models.
Correlations between DT and RF (0.962) and between LGBM and CatB
(0.969) are particularly high.
Consistent with Table~\ref{tab:model_performance} and
Figure~\ref{fig:model_performance_timeseries},
these results suggest that the choice between bagging and boosting
may affect both estimation performance and individual bond valuations.
The rank correlation between WLS (IS) and WLS (OOS) is 0.993,
indicating that differences in estimation performance between
IS and OOS evaluations have limited implications for relative
value rankings.

\subsection{Investment Performance}
\label{subsec:investment_performance}

This subsection compares the investment performance of RVD-
and RVM-based strategies and examines how tree weighting schemes
and the number of similar bonds affect investment performance
and portfolio turnover.

RVD-based strategies perform well across all five valuation models,
with annualized Q1--Q5 returns ranging from $3.77\%$ to $4.21\%$.
Despite differences in estimation performance
reported in Table~\ref{tab:model_performance},
no clear relationship is observed between estimation performance
and investment performance.

\begin{figure}[t]
  \centering
  \includegraphics[width=\linewidth]{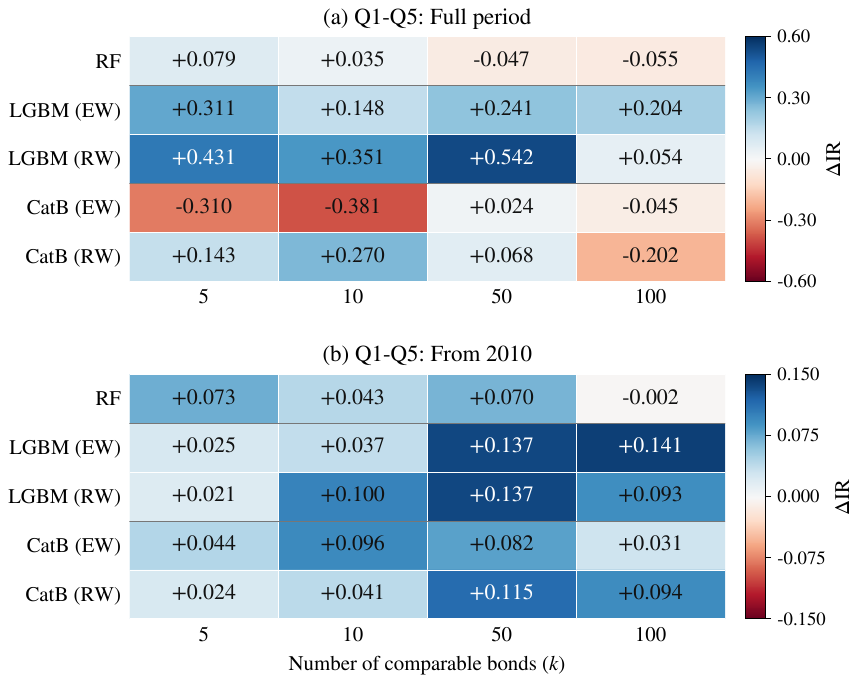}
  \caption{Changes in the IR of Q1--Q5
    ($\Delta\mathrm{IR}:=\mathrm{IR}_{\mathrm{RVM}}-\mathrm{IR}_{\mathrm{RVD}}$).
    Panels (a) and (b) show the full sample period
    and the period from 2010 onward, respectively.
    $k$ denotes the number of similar bonds,
    EW denotes equal weighting, and RW denotes error-reduction weighting.
    Color scales differ across panels.}
  \label{fig:delta_ir_rvd_rvm}
\end{figure}

Figure~\ref{fig:delta_ir_rvd_rvm} presents changes in the IR
of Q1--Q5 when switching from RVD to RVM
within the same valuation model.
Over the full sample period, IR improvements vary across models,
weighting schemes, and numbers of similar bonds.
LGBM exhibits improvements across all specifications,
whereas CatB exhibits substantial differences between EW and RW
for small $k$.
Thus, even for the same trained model, the similarity measure
may substantially affect investment performance.

As shown in Figure~\ref{fig:cumulative_return_rvd_rvm}
in Appendix~\ref{app:performance_statistics},
substantial differences in investment performance are observed
around the financial crisis.
We therefore also examine the period from 2010 onward.
IR improves relative to RVD in 19 of 20 specifications,
suggesting that exploiting learned bond similarities
may outperform directly using model predictions.

Although no universally optimal $k$ is identified,
the arithmetic means of IR improvements from 2010 onward are
$0.037$, $0.063$, $0.108$, and $0.071$
for $k=5,10,50,100$, respectively.
Small $k$ may result in unstable valuation benchmarks,
whereas large $k$ may include less similar bonds,
suggesting a trade-off between benchmark stability
and the precision of bond selection.

Table~\ref{tab:turnover_rvm} reports annualized turnover
for RVM-based Q1 portfolios.
\begin{table}[t]
  \centering
  \caption{Annualized turnover of RVM-based Q1 portfolios
    (\%, two-way).
    $k$, EW, and RW follow Figure~\ref{fig:delta_ir_rvd_rvm}.}
  \label{tab:turnover_rvm}
  \small
  \setlength{\tabcolsep}{8pt}
  \renewcommand{\arraystretch}{1.1}
  \begin{tabular}{lrrrr}
    \toprule
    Model & $k=5$ & $k=10$ & $k=50$ & $k=100$ \\
    \midrule
    \multicolumn{5}{l}{\textit{Panel A. Full Sample Period}} \\
    \midrule
    RF (EW)   & 470.98 & 453.55 & 433.14 & 429.72 \\
    LGBM (EW) & 472.25 & 455.23 & 435.09 & 433.47 \\
    LGBM (RW) & 470.19 & 456.16 & 433.63 & 431.43 \\
    CatB (EW) & 462.50 & 440.46 & 421.59 & 413.82 \\
    CatB (RW) & 467.53 & 449.07 & 429.30 & 425.04 \\
    \midrule
    \multicolumn{5}{l}{\textit{Panel B. From 2010 Onward}} \\
    \midrule
    RF (EW)   & 451.52 & 431.93 & 410.23 & 407.40 \\
    LGBM (EW) & 455.24 & 435.46 & 414.34 & 411.13 \\
    LGBM (RW) & 451.99 & 434.24 & 412.25 & 408.04 \\
    CatB (EW) & 446.80 & 420.79 & 400.99 & 391.97 \\
    CatB (RW) & 451.42 & 428.96 & 408.43 & 403.08 \\
    \bottomrule
  \end{tabular}
\end{table}
In both periods, turnover decreases monotonically with $k$
across all specifications.
Increasing $k$ may improve the temporal stability of RVM
by mitigating the effects of individual spread changes
and changes in the set of similar bonds
on the median valuation benchmark.

From 2010 onward, $k=50$ yields the largest average improvement
in IR, with lower turnover than $k=5$ and $k=10$.
Given transaction costs in corporate bond markets,
both IR and turnover should be considered when selecting $k$.

\section{Conclusion and Discussion}
\label{sec:conclusion}

This study examines how corporate bond valuation model choice
affects spread explanatory power, relative valuation,
and investment performance using WLS and four tree-based models
(DT, RF, LGBM, and CatB).
By comparing RVD and RVM, we also examine how the use of
information from trained models affects investment performance.

In the OOS evaluation, DT and RF exhibit lower $R^2$ than WLS,
whereas LGBM and CatB achieve superior estimation performance.
These results suggest that not only model flexibility but also
learning approaches, such as bagging and boosting, may be important.
Meanwhile, the time-series dynamics of spread explanatory power
appear robust to both model choice and differences between
IS and OOS evaluations.

RVD-based strategies perform well across all models.
Despite differences in estimation performance between
WLS (IS) and WLS (OOS), their investment performance is similar.
No clear relationship is observed between estimation performance
and investment performance, suggesting that greater spread
explanatory power does not necessarily improve the ability
to identify investment opportunities.

For RVM-based strategies constructed following
Saha et al.~\cite{Saha_et_al:2024},
IR improves relative to RVD in 19 of 20 specifications
from 2010 onward.
Both tree weighting schemes for computing bond similarity
and the number of similar bonds affect investment performance,
while turnover decreases monotonically with the number of similar bonds.
These findings highlight the importance of both model choice
and how information from trained models is utilized
in corporate bond investing.

Future research could incorporate issuer-level financial and
equity market information, explore alternative measures of
bond similarity, and evaluate investment performance
accounting for transaction costs.

\bibliographystyle{splncs04}
\bibliography{references}

\appendix

\section{Performance Statistics}
\label{app:performance_statistics}

This section provides additional results on the investment
performance of RVD- and RVM-based strategies,
including performance statistics and cumulative returns.

Table~\ref{tab:performance_rvd} reports the investment performance
of RVD-based Q1--Q5 portfolios.
\begin{table}[t]
  \centering
  \caption{
        Investment performance of RVD-based Q1$-$Q5 portfolios.
        Panel A reports the results for the full sample period
        (March 2006 to November 2026),
        while Panel B covers January 2010 to November 2026.
        WLS (IS) uses RVD based on in-sample estimates,
        whereas all other specifications use RVD based on
        out-of-sample estimates.
    }
  \label{tab:performance_rvd}
  \small
  \setlength{\tabcolsep}{8pt}
  \renewcommand{\arraystretch}{1.1}
  \begin{tabular}{lrrrr}
    \toprule
    Model & AR (\%) & TE (\%) & IR & MDD (\%) \\
    \midrule
    \multicolumn{5}{l}{\textit{Panel A. Full Sample Period}} \\
    \midrule
    WLS (IS)  & 4.180 & 3.001 & 1.393 &  5.781 \\
    WLS (OOS) & 4.091 & 2.957 & 1.384 &  5.581 \\
    DT        & 3.767 & 3.520 & 1.070 & 11.699 \\
    RF        & 4.212 & 2.743 & 1.536 &  4.790 \\
    LGBM      & 3.904 & 3.299 & 1.183 &  9.887 \\
    CatB      & 4.061 & 2.851 & 1.424 &  6.327 \\
    \midrule
    \multicolumn{5}{l}{\textit{Panel B. From 2010 Onward}} \\
    \midrule
    WLS (IS)  & 3.574 & 2.040 & 1.752 & 5.310 \\
    WLS (OOS) & 3.509 & 2.037 & 1.723 & 5.264 \\
    DT        & 3.527 & 1.802 & 1.958 & 4.376 \\
    RF        & 3.585 & 1.881 & 1.906 & 4.790 \\
    LGBM      & 3.581 & 1.955 & 1.831 & 5.088 \\
    CatB      & 3.559 & 1.919 & 1.855 & 4.926 \\
    \bottomrule
  \end{tabular}
\end{table}
Over the full sample period, annualized returns range from
$3.77\%$ to $4.21\%$ across all valuation models.
While differences in annualized returns across models
are relatively small, larger differences are observed
in TE and MDD.
In particular, RF exhibits the lowest TE and MDD
and achieves the highest IR.

From 2010 onward, all tree-based models achieve higher IRs
than WLS (OOS).
Moreover, the difference between the highest and lowest IRs
decreases from $0.466$ over the full sample period
to $0.235$ from 2010 onward.
These results suggest that the effect of valuation model choice
on investment performance may vary across market environments.

Despite differences in estimation performance between
WLS (IS) and WLS (OOS), their investment performance is similar.
No clear relationship is observed between the estimation
performance reported in Table~\ref{tab:model_performance}
and investment performance, suggesting that superior estimation
performance does not necessarily lead to better investment performance.

\begin{figure}[t]
  \centering
  \includegraphics[width=\linewidth]{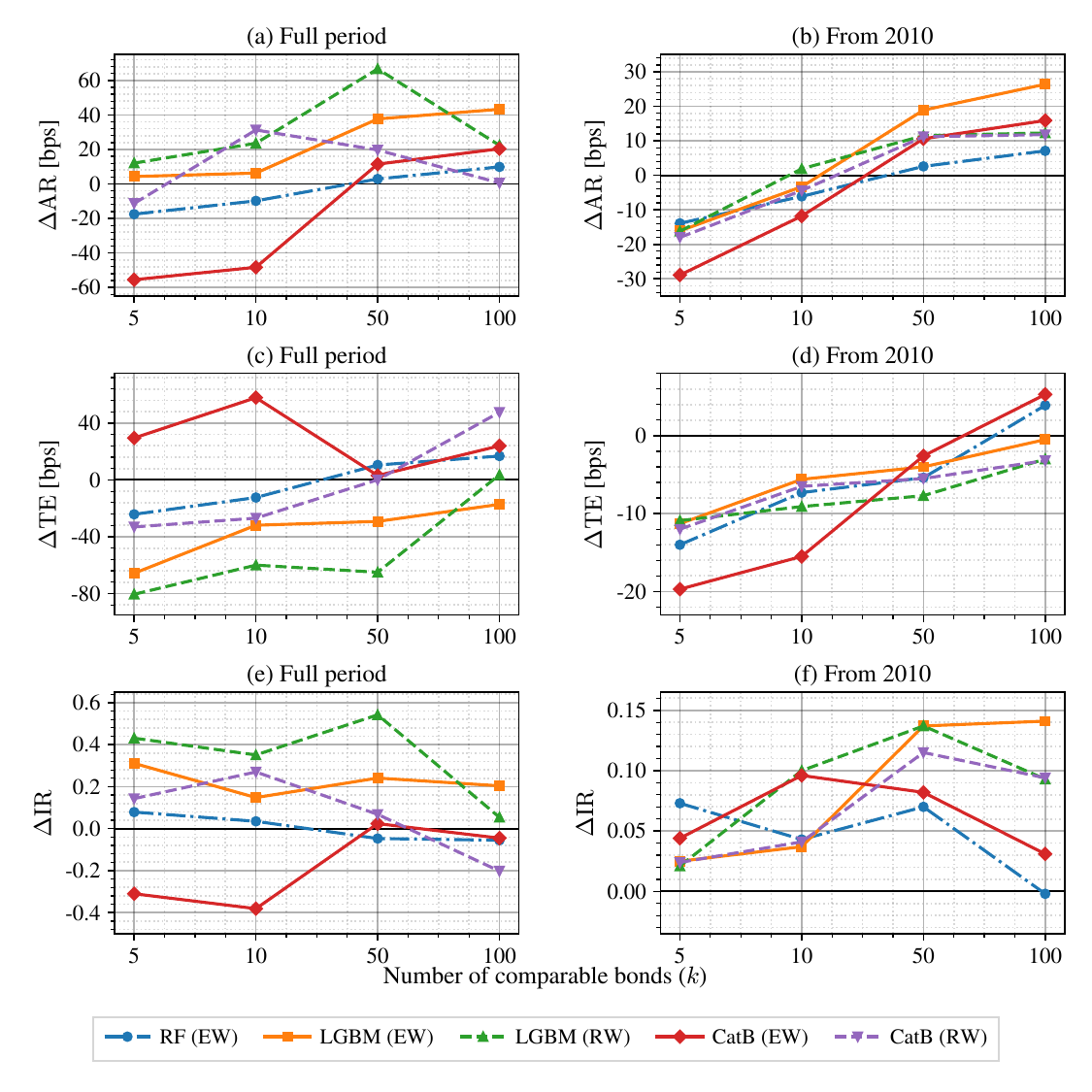}
  \caption{Changes in AR, TE, and IR of Q1--Q5
    from RVD to RVM within the same valuation model.
    The left and right columns show the full sample period
    and the period from 2010 onward, respectively.
    $k$, EW, and RW follow Figure~\ref{fig:delta_ir_rvd_rvm}.
    Changes in AR and TE are expressed in basis points (bps).
    Vertical axis scales differ across panels.}
  \label{fig:delta_ar_te_ir_rvd_rvm}
\end{figure}

Figure~\ref{fig:delta_ar_te_ir_rvd_rvm} shows the changes
in AR, TE, and IR for Q1$-$Q5 when switching from RVD to RVM
within the same valuation model.
Over the full sample period, the improvement in IR
varies depending on valuation model choice,
tree weighting scheme, and the number of similar bonds.
For LGBM, IR improves across all specifications,
whereas for CatB, substantial differences between EW and RW
are observed when the number of similar bonds is small.
Neither AR nor TE exhibits a consistent monotonic relationship
with $k$ across specifications.

From 2010 onward, IR improves relative to RVD
in 19 of 20 specifications.
Both AR and TE increase monotonically with $k$
across all specifications.
These results suggest a trade-off between return and risk
when selecting the number of similar bonds.

\begin{figure}[t]
  \centering
  \includegraphics[
    width=\linewidth,
    height=0.88\textheight,
    keepaspectratio
  ]{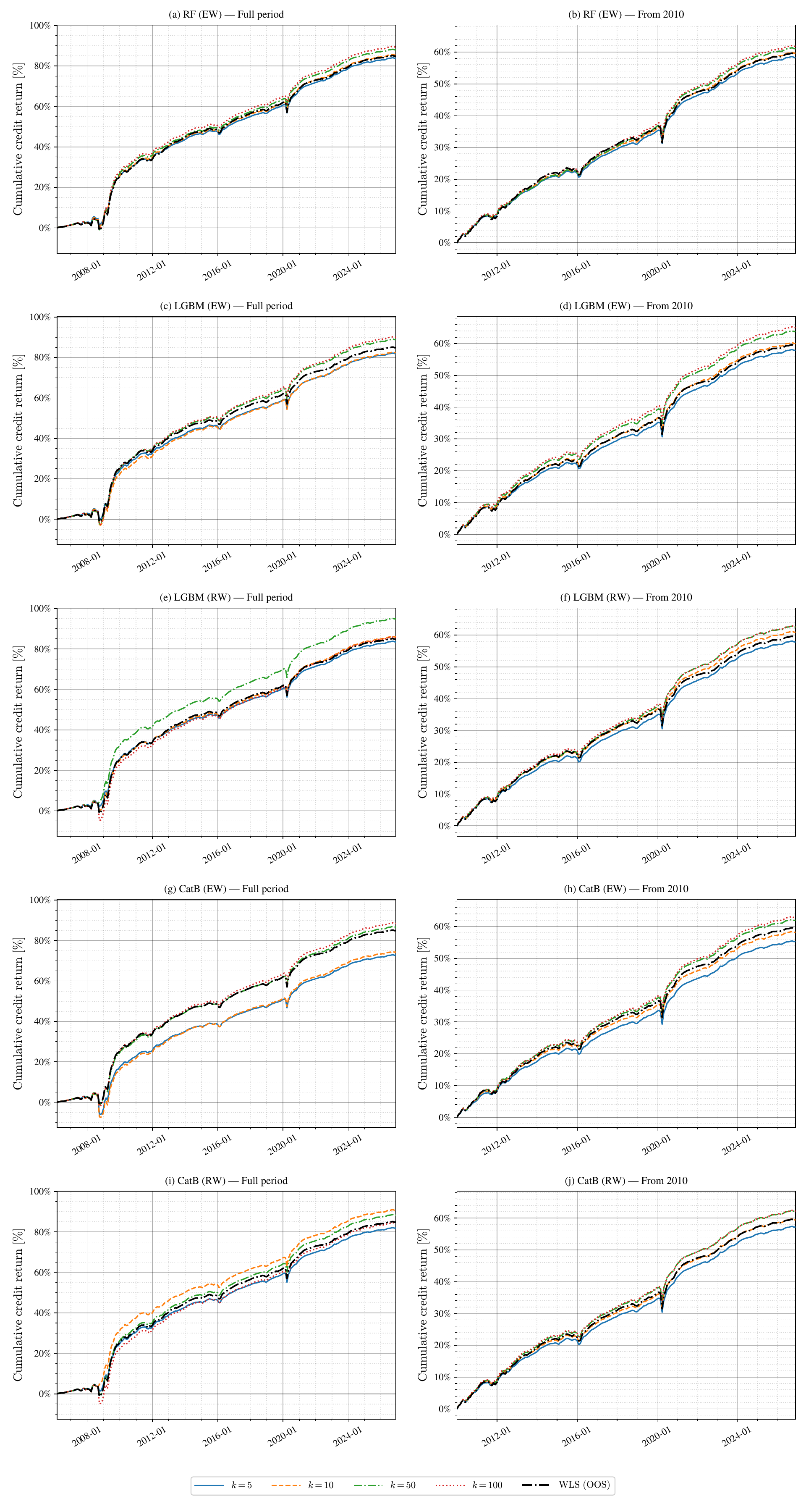}
  \caption{Cumulative sums of Q1--Q5 credit returns
    for RVM-based strategies and RVD based on WLS (OOS).
    The left and right columns show the full sample period
    and the period from 2010 onward, respectively.
    $k$, EW, and RW follow Figure~\ref{fig:delta_ir_rvd_rvm}.}
  \label{fig:cumulative_return_rvd_rvm}
\end{figure}

Figure~\ref{fig:cumulative_return_rvd_rvm} shows the cumulative sums
of Q1$-$Q5 credit returns based on RVM-based strategies and the RVD-based strategy using WLS (OOS).
Over the full sample period, relatively large differences
in investment performance are observed around the financial crisis,
depending on valuation model choice, tree weighting scheme,
and the number of similar bonds.
In particular, for CatB, specifications with smaller numbers
of similar bonds perform poorly under EW,
while RW improves their investment performance.

From 2010 onward, cumulative returns exhibit broadly similar
time-series dynamics across specifications.
However, regardless of valuation model choice
and tree weighting scheme,
the final cumulative return for $k=5$ is lower than
those for the other values of $k$.

\end{document}